\documentclass[aps,prl,reprint,superscriptaddress,floatfix,longbibliography]{revtex4-2}
\usepackage{amsmath,amssymb,amsthm,bm,graphicx,mathtools}
\usepackage{xcolor}
\usepackage[T1]{fontenc}
\usepackage[colorlinks=true,allcolors=blue]{hyperref}
\usepackage[nameinlink,noabbrev]{cleveref}

\newtheoremstyle{prlresult}
 {0pt} 
 {0pt} 
 {\normalfont} 
 {\parindent} 
 {\normalfont\itshape} 
 {\textemdash} 
 {0pt} 
 {\thmname{#1}\thmnumber{ #2}\thmnote{ (#3)}}

\theoremstyle{prlresult}

\newtheorem{theorem}{Theorem}
\newtheorem{proposition}{Proposition}
\newtheorem{corollary}{Corollary}
\crefname{theorem}{Theorem}{Theorems}
\crefname{proposition}{Proposition}{Propositions}
\crefname{corollary}{Corollary}{Corollaries}
\crefname{section}{Sec.}{Secs.}
\crefname{equation}{Eq.}{Eqs.}
\Crefname{equation}{Equation}{Equations}
  \newcommand{\Tr}{\operatorname{Tr}}
\newcommand{\Var}{\operatorname{Var}}

\newcommand{\erf}{\operatorname{erf}}
\newcommand{\iu}{\mathrm{i}}

\newcommand{\one}{\mathbb{I}}
\newcommand{\ket}[1]{|#1\rangle}

\newcommand{\mean}[1]{\langle#1\rangle}
\definecolor{ngreen}{rgb}{0.2,0.7,0.2}

\definecolor{npurple}{rgb}{0.6, 0.3, 0.8}

\newcommand{\ignore}[1]{}

\begin{document}
\title{Resource Count Restores the Heisenberg Limit in Quantum Metrology}

\author{Haojie Wang$^{\ddagger}$}
\address{State Key Laboratory of Artificial Microstructure and Mesoscopic Physics, School of Physics, Frontiers Science Center for Nano-optoelectronics, $\&$ Collaborative Innovation Center of Quantum Matter, Peking University, Beijing 100871, China}
\affiliation{Hefei National Laboratory, Hefei 230088, China}

\author{Shuheng Liu$^{\ddagger}$}
\email{liushuheng@pku.edu.cn}
\address{State Key Laboratory of Artificial Microstructure and Mesoscopic Physics, School of Physics, Frontiers Science Center for Nano-optoelectronics, $\&$ Collaborative Innovation Center of Quantum Matter, Peking University, Beijing 100871, China}

\author{Ningxin Kong}
\address{State Key Laboratory of Artificial Microstructure and Mesoscopic Physics, School of Physics, Frontiers Science Center for Nano-optoelectronics, $\&$ Collaborative Innovation Center of Quantum Matter, Peking University, Beijing 100871, China}

\author{Shaowei Du}
\address{State Key Laboratory of Artificial Microstructure and Mesoscopic Physics, School of Physics, Frontiers Science Center for Nano-optoelectronics, $\&$ Collaborative Innovation Center of Quantum Matter, Peking University, Beijing 100871, China}

\author{Yu Xiang}
\address{Ministry of Education Key Laboratory for Nonequilibrium Synthesis and Modulation of Condensed Matter, Shaanxi Province Key Laboratory of Quantum Information and Quantum Optoelectronic Devices, School of Physics, Xi'an Jiaotong University, Xi'an, 710049, China}

\author{Valerio Scarani}
\address{Centre for Quantum Technologies, National University of Singapore, 3 Science Drive 2, Singapore 117543}
\address{Department of Physics, National University of Singapore, 2 Science Drive 3, Singapore 117542}

\author{Qiongyi He}
\email{qiongyihe@pku.edu.cn}
\address{State Key Laboratory of Artificial Microstructure and Mesoscopic Physics, School of Physics, Frontiers Science Center for Nano-optoelectronics, $\&$ Collaborative Innovation Center of Quantum Matter, Peking University, Beijing 100871, China}
\affiliation{Hefei National Laboratory, Hefei 230088, China}
\address{Collaborative Innovation Center of Extreme Optics, Shanxi University, Taiyuan, Shanxi 030006, China}

\begin{abstract}
In quantum metrology, the Heisenberg limit fundamentally constrains how estimation precision scales with the resources used to encode a parameter.
Yet some schemes appear to surpass this limit because neither the number of queries nor the mean probe energy alone can fully identify the resources consumed over successive queries.
Here, we introduce a resource count $C$ that captures these resources by summing the mean absolute values of the generators in the states actually entering the queries. We prove that the worst-case estimation error obeys a Heisenberg-type bound in $C$ for both definite and superposed causal orders. In terms of $C$, the apparent super-Heisenberg scalings of nonlinear, critical, noncommutativity-enhanced, and superposed-order schemes all collapse to the Heisenberg limit, with the quantum Fisher information (QFI) quadratic in $C$. 
For both continuous- and discrete-variable systems, the largest QFI can scale as an arbitrary power of the number of queries while remaining quadratic in the required count $C$. These results trace super-Heisenberg scaling to the per-query resource use and establish $C$ as a common resource scale for assessing metrological schemes.
\end{abstract}

\maketitle

\emph{Introduction.}\textemdash
Quantum metrology exploits quantum effects to enhance the precision of parameter estimation, with the ultimate precision, i.e., the Heisenberg limit, fundamentally constrained by the resources employed in the measurement protocol \cite{Giovannetti2011,RevModPhys.90.035006,PRXQuantum.3.010202}. These resources are commonly quantified by the mean energy or particle number of the probe, or by the number of queries, i.e., uses of the parameter-encoding operation \cite{Giovannetti2006,Higgins2007,PezzeSmerzi2008,39bt-37yl}. However, neither measure alone fully captures the resources involved in a general sequential encoding protocol. An energy-based measure overlooks how the resources accumulate through repeated queries \footnote{A phase shift $U_\theta=e^{-\mathrm{i} \theta \hat{n}}$ leaves the mean energy of the probe unchanged, yet the information about $\theta$ keeps growing with the number of queries. For a pure input, the QFI for $\theta$ after $N$ queries is $4 N^2 \operatorname{Var}(\hat{n})$.}, whereas a query-based measure neglects how much energy each individual query involves \footnote{Identical position displacements $e^{-\mathrm{i} x P}$ applied in succession each cost more mean energy than the one before. For a vacuum input, $N$ such queries increase the mean energy of the probe by an amount proportional to $N^2$.}. In particular, the state entering each query depends on the preceding operations and their order \cite{YuanFung2015,LiuYuan2017,PangJordan2017,LiuTensor2024,Kong2026}, so different queries need not involve the same energy. 
This raises the question of how to define a resource measure that combines the strengths of energy- and query-based counting while overcoming their respective limitations.

This question is sharpened by schemes that appear to surpass the Heisenberg limit when the resources are quantified conventionally. Such apparent super-Heisenberg scaling arises from nonlinear interactions \cite{Boixo2007,Napolitano2011}, critical dynamics \cite{Rams2018,KongCritical2026}, noncommuting operations \cite{Kong2026}, and superposed causal orders. A striking example is provided by the coherent superposition of the orders of $N$ position and $N$ momentum displacement operations, which can achieve an estimation error scaling as $N^{-2}$, surpassing the $N^{-1}$ scaling of the corresponding definite-order strategies, even though the initial energy of the probe is independent of $N$ \cite{Zhao2020,Yin2023,Guo2025Switch}. Such an enhancement, however, does not necessarily imply a violation of the fundamental resource-based Heisenberg limit \cite{Zwierz2010,Rams2018}, as the resources accumulated during sequential encoding may depend on the intermediate states and the order of the operations. This motivates a more general resource framework that consistently accounts for the encoding resources in both definite and superposed causal orders \cite{Oreshkov2012,Chiribella2013,Procopio2015,Rubino2017,Rozema2024}, allowing their ultimate precision limits and potential advantages \cite{PhysRevLett.130.070803,PhysRevLett.131.090801,Mothe2024,Hayashi2025ICO,ChenYang2026,Hu2026} to be assessed on equal footing.

\begin{figure}[t]
\includegraphics[width=\columnwidth]{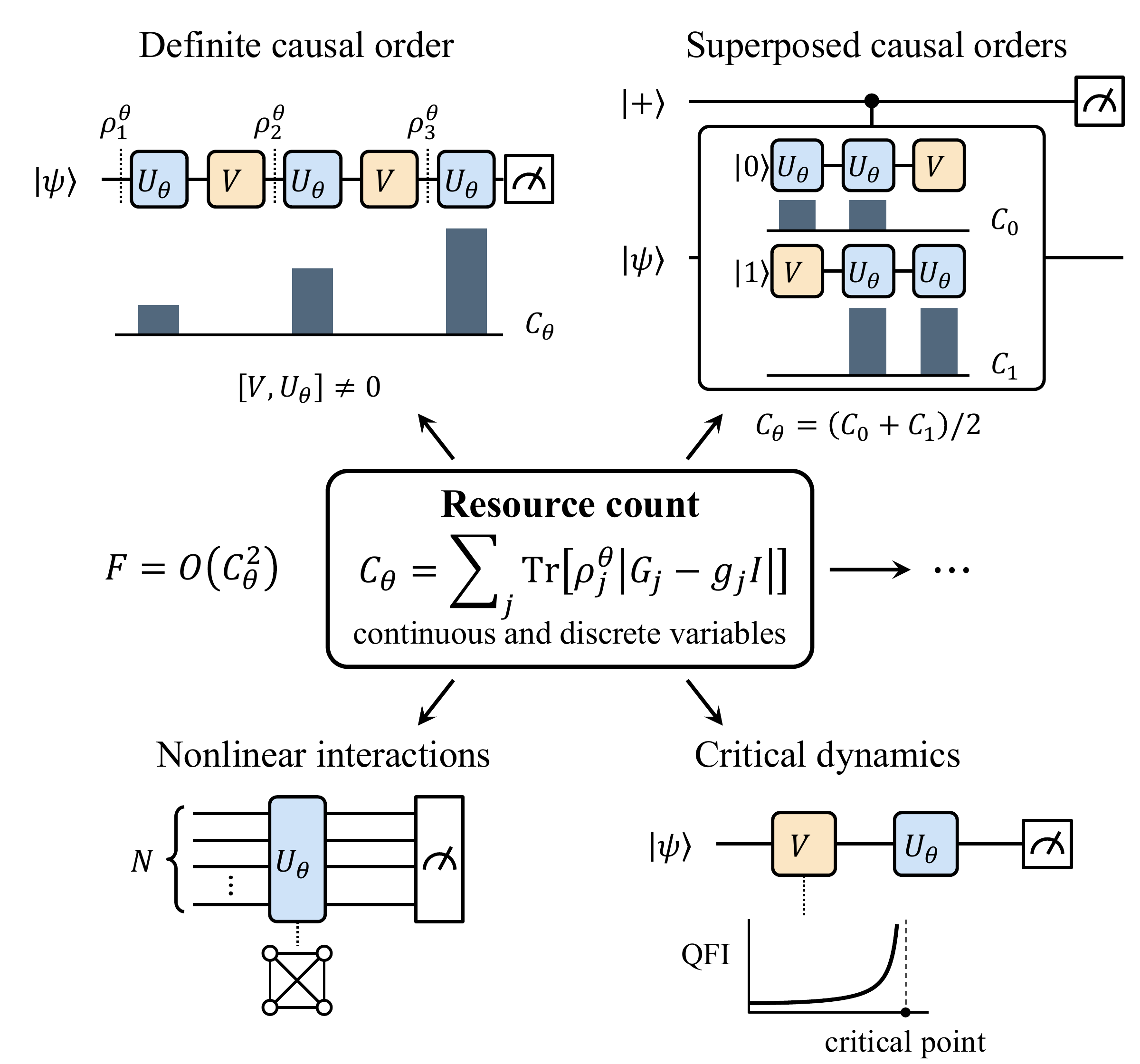}
\caption{A common resource count in quantum metrology. In a definite causal order (upper left), the bars show the contributions to the resource count $C_\theta$ from successive encoding operations $U_\theta$. Each contribution is evaluated in the probe state entering that operation and can therefore depend on the preceding controls $V$. In superposed causal orders (upper right), a control qubit coherently superposes two orders of the same operations. For the equal superposition shown, $C_\theta=(C_0+C_1)/2$ is the average of the two branch counts. The same definition applies to both continuous- and discrete-variable systems, including schemes with nonlinear encoding (lower left) or probe preparation near a critical point (lower right). Under the moment condition of Proposition~\ref{prop:local_QFI}, the quantum Fisher information $F$ grows at most quadratically with the resource count, $F=O(C_\theta^2)$, as required by Heisenberg scaling.}
\label{fig:1}
\end{figure}

\label{intro:contributions}
In this work, we introduce a resource count $C$ that quantifies the resources actually consumed by the encoding, and show that these scalings are Heisenberg limited with respect to $C$ in both continuous- and discrete-variable systems. The count sums the mean absolute values of the generators \cite{Zwierz2012,HallWiseman2012NJP} in the states entering the queries (Fig.~\ref{fig:1}), thereby reflecting both the number of queries and the energy of the probe at each query. We prove a Heisenberg-type bound for this count. Over a parameter interval, the worst-case estimation error is at least $1/(8 C)$ for both definite and superposed orders. Previously studied super-Heisenberg scalings all comply with this bound. In particular, for superposed orders of position and momentum displacements \cite{Zhao2020,Yin2023}, nonlinear metrology \cite{Boixo2007,PhysRevLett.100.220501,Napolitano2011}, critical metrology \cite{KongCritical2026}, and noncommutativity-enhanced metrology \cite{Kong2026}, the quantum Fisher information (QFI) scales as $C^2$.

We then examine the contribution of the superposition of orders itself, i.e., the QFI gain over the classical mixture of the same orders, and show that it is at most quadratic in $C$. Moreover, we determine the spectral width required for discrete-variable systems to recover the continuous-variable scalings. The largest QFI can then scale as an arbitrary power of the number of queries, yet remains quadratic in the required resource count. 
As illustrated in Fig.~\ref{fig:1}, the resource count $C$ thus provides a common resource scale for definite and superposed orders, against which different metrological schemes can be assessed.

\emph{Resource count per operation.}\textemdash
Let us consider a single encoding operation $U_j(\theta)=e^{-\iu\theta G_j}$, where the self-adjoint generator $G_j$ incorporates the coupling strength, the interaction time and the units of the parameter.
A spectral component of the input at the value $\lambda$ acquires the phase factor $e^{-\iu \lambda\theta}$. Imposing additivity under subdivision and invariance under sign change (see the End Matter), the resource for each query is quantified by the expectation value of $|G_j-g_j\one|$, where $g_j$ is a fixed reference value \cite{Zwierz2012,HallWiseman2012NJP}.
For generators that measure an excitation such as a photon number or an energy, $g_j$ is the lower edge of the spectrum because the excitation is absent there. For generators such as the quadratures $X$ and $P$ whose positive and negative values are related symmetrically, $g_j$ is zero because the two signs are equivalent.
Such resource depends on the order of operations which changes the intermediate states acted by subsequent encoding. 
We therefore define the resource count by evaluating it in sequential input states and summing over all queries:
\begin{equation}
C_\theta=\sum_{j=1}^{M}\Tr \left[\rho_j^{\theta} |G_{j}-g_j I|\right],
\label{eq:Count}
\end{equation}
where $\rho_j^\theta$ is the joint state of the probe and any ancillas immediately before the $j$th encoding operation at the parameter value $\theta$, and $G_j=\iu U_j^\dagger\partial_\theta U_j$ is the generator of that operation with respect to the parameter $\theta$ to be estimated \cite{PangBrun2014}.
For each local generator, we use the same reference value across all strategies compared.
The definition applies to both discrete and continuous spectra and requires only finite first absolute moments.

The count recovers common resource measures. For $N$ consecutive passes through an optical phase shifter $e^{-\iu\theta\hat{n}}$, $G_j=\hat n$ is the photon-number operator, and $g_j=0$ is its lowest eigenvalue, giving $C=N\mean{\hat n}$. Evolution under $U_\theta=e^{-i\theta T H/\hbar}$ encodes $\theta$ with $G=T H/\hbar$ and $g=T E_0/\hbar$, giving $C=T(\mean{H}-E_0)/\hbar$, where $E_0$ is the ground-state energy of $H$.
In oscillator units, a position displacement $e^{-\iu\theta P}$ has $G=P$ and reference $g=0$. Its count is $C=\mean{|P|}\le\sqrt{\mean{P^2}}\le\sqrt{2 E}$, where $E=\mean{X^2+P^2}/2$ is the oscillator energy at the query input.
Thus, the energy bounds the resource used by each displacement, while higher-order couplings involve higher moments of the probe observables.

\emph{Heisenberg bound on the estimation error.}\textemdash
We assess the precision over a parameter interval, using certain measurement and estimator throughout.
At a single value of the parameter, the QFI can be made arbitrarily large at a fixed count \cite{Berry2012,Tsang2012}.
However, a large local QFI does not by itself guarantee accurate estimation over an interval \cite{DurkinDowling2007,Berry2009,Giovannetti2012SubHeisenberg,Giovannetti2012Bounds,HallBerryZwierzWiseman2012}.
For an interval $I$ of width $\ell$, we therefore use the worst-case root-mean-square error $\Delta_I=\sup_{\theta\in I}\sqrt{\mathbb E_\theta[(\hat\theta-\theta)^2]}$ of the estimator $\hat\theta$.
The resource is the largest count $C_I=\sup_{\theta\in I} C_\theta$ on the interval.
For finite $C_I$, the Heisenberg bound takes the following form.

\begin{theorem}
\label{thm:Error}
For a finite sequence of queries with fixed self-adjoint generators, in definite or coherently superposed orders, with parameter-independent input and unitary controls, every measurement and estimator satisfies
\begin{equation}
C_I\Delta_I\ge\frac18 ,
\label{eq:Error}
\end{equation}
as long as $\Delta_I\le\ell/4$.
\end{theorem}
Thus, the error cannot fall faster than the inverse of the resource count, in definite and superposed orders alike. If the error is to decrease faster than the inverse of the number of queries, the resource per query must grow with this number. The proof in Sec.~S1 of the Supplemental Material (SM)~\cite{SupplementalMaterial} tracks the overlap between outputs at two parameter values through the circuit. Parameter-independent controls preserve this overlap, and the resource at the input of each query bounds its change.
This extends the overlap arguments for a single encoding \cite{Giovannetti2012Bounds,Giovannetti2012SubHeisenberg,HallWiseman2012NJP,Tsang2012} to the sequence in any order.
The resource count also bounds the local QFI under a moment condition as shown in Proposition~\ref{prop:local_QFI}.
\begin{proposition}[Local QFI bound under a moment condition]
\label{prop:local_QFI}
In the setting of \cref{thm:Error}, fix $\theta$ and evaluate expectations in the input state of each query. Suppose that $4\langle |G_j-g_j I |^2\rangle \le B\langle |G_j-g_j I |\rangle^2$ for every query $j$, with a common finite constant $B$ independent of protocol size. Then the local QFI satisfies
\begin{equation}
F \le B C^2.
\label{eq:local-qfi-moment-bound}
\end{equation}
\end{proposition}

The proof is given in Sec.~S2 of the SM. In particular, a Gaussian distribution of the generator for each query implies $F\le2\pi C^2$. Table~\ref{tab:Examples} lists the count and the QFI of several schemes that achieve high QFI, some of which exhibit apparent super-Heisenberg scaling: in all cases, $F$ is found to be proportional to $C^2$ (see the End Matter for the derivations).

\begin{table}[t]
\caption{Resource count $C$ and QFI $F$ for six schemes with enhanced precision. In each case, $F \propto C^2$, consistent with Proposition~\ref{prop:local_QFI}.}
\label{tab:Examples}
\begin{ruledtabular}
\begin{tabular}{lll}
Scheme & $C$ & $F$\\
\hline
1. Many-body interactions \cite{Boixo2007} & $\propto N^k$ & $4 C^2$\\
2. Exponential enhancement \cite{PhysRevLett.100.220501} & $2^{N-1}$ & $4 C^2$\\
3. Photon-photon interaction \cite{Napolitano2011} & $\propto N^{3/2}$ & $\simeq2\pi C^2$\\
4. Single-mode shearing \cite{Kong2026} & $\propto N^3$ & $8 C^2$\\
5. Critical evolution \cite{KongCritical2026} & $\propto(1-g^2)^{-1/2}$ & $2\pi C^2$\\
6. Superposed orders \cite{Zhao2020,Yin2023} & $\simeq N^2/2$ & $\simeq4 C^2$\\
\end{tabular}
\end{ruledtabular}
\end{table}

\textit{Example with nonlinear encoding.}\textemdash Let $N$ known operations $V=e^{-\iu X^2}$ act on the vacuum before $N$ queries $U_\theta=e^{-\iu\theta P^2}$, an instance of noncommutativity-enhanced metrology \cite{Kong2026}.
The operations $V$ transform $P$ into $P-2 N X$ and raise $\mean{P^2}$ from $1/2$ to $(1+4 N^2)/2$, which is the count of each query.
The distribution of the generator is non-Gaussian, and the count and the QFI are
\begin{equation}
\begin{aligned}
C&=\frac{N(1+4 N^2)}2,\\
F&=2 N^2(1+4 N^2)^2 = 8 C^2.
\end{aligned}
\label{eq:ShearCount}
\end{equation}
The QFI and the count then scale as $N^6$ and $N^3$, respectively, and remain quadratically related.

\emph{QFI gain from a superposition of orders.}\textemdash
Interference between orders can reveal the phases accumulated by their queries on different input states. Consider a finite set of orders of the same encoding operations, coherently superposed with parameter-independent weights $w_b>0$, where $\sum_b w_b=1$, on a common parameter-independent pure input $|\psi\rangle$: $|\Phi_\theta\rangle=\sum_b \sqrt{w_b} |b\rangle\otimes U_b(\theta) |\psi\rangle$, 
where $|b\rangle$ are orthonormal control states labeling the orders and $U_b(\theta)$ is the unitary of the whole sequence in order $b$, i.e., the ordered product of the encoding operations $U_j(\theta)$ and any known operations.
For each order, let $h_b=i U_b^\dagger\partial_\theta U_b$, $\mu_b=\langle\psi|h_b |\psi\rangle$, and $F_b=4\operatorname{Var}_{\psi}(h_b)$. The classical mixture of such labels has $F_{\rm cl}=\sum_b w_b F_b$ and the same average resource count $C_\theta=\sum_b w_b C_b$, where $C_b$ is the count in order $b$.

\begin{proposition}[QFI gain and the range of accumulated means]
\label{prop:Means}
\label{prop:Range}
For finite variances of the local generators, the QFI of the joint control-target state satisfies
\begin{equation}
F_{\rm coh}-F_{\rm cl}
=4\Var_{\bm w}(\mu_b)
\le(\mu_+-\mu_-)^2,
\label{eq:ResponseRange}
\end{equation}
where $\mu_-$ and $\mu_+$ are the smallest and largest means over the allowed orders at the parameter value under consideration. 
For any number of orders with the same reference value for each encoding operation, we obtain
\begin{equation}
\begin{aligned}
F_{\rm coh}-F_{\rm cl}
&\le 4\frac{1-w_{\min}}{w_{\min}} C_\theta^2,
\end{aligned}
\label{eq:WeightedMeans}
\end{equation}
where $w_{\min}$ is the smallest weight.
In particular, two orders with equal weights yield
\begin{equation}
F_{\rm coh}-F_{\rm cl}=(\mu_1-\mu_0)^2\le4 C_\theta^2.
\label{eq:Means}
\end{equation}
\end{proposition}

Superposing more orders therefore cannot raise the gain of QFI above that of the two extremal orders.
Each $\mu_b$ is the sum of the expectation values of the generators in the actual input states of order $b$. For repeated queries of one generator, a change of its mean produced by a known operation contributes to all later queries. 
The accumulated change therefore depends on both its magnitude and the number of queries that follow [see Eq.~(S11) of the SM]. If the target states coincide up to a phase for all parameter values, the whole gain is accessible from the control.
Sections~S3~A and~S3~B of the SM give the proof of Proposition~2 and the query expansion of $\mu_b$, respectively.

\textit{Example in superposed orders.}\textemdash An equal superposition of the two orders of the groups of $N$ position and $N$ momentum displacements encodes only the product $A=\bar{x}\bar{p}$ of their mean displacements in the control \cite{Zhao2020}. Both mean displacements may be unknown. For any parameter variation normalized by $\bar{p} \partial_\theta \bar{x}+\bar{x} \partial_\theta \bar{p}=1$, the relative phase $N^2 A$ implies $C_\theta\ge N^2/2$ by \cref{eq:Means}.
Since an estimator of $A$ must remain valid for every such variation, we take the count of $A$ as the minimum $C_A$ of $C_\theta$ over these variations.
For a vacuum input, the count and the QFI of the control are
\begin{equation}
\begin{aligned}
C_A&= \frac{N^2}2+O(N),\\
F_{{\rm ctrl},A}&= N^4 \simeq 4 C_A^2,
\end{aligned}
\label{eq:DisplacementCount}
\end{equation}
and asymptotically saturate the bound in \cref{eq:Means} (see the End Matter).

\emph{Spectral width and resource requirements.}\textemdash
\label{block:SecondConclusion}
The spectrum of the generator limits how far known operations can change the accumulated means. For a discrete-variable system, represented here by a probe with finite levels, the same spectrum also bounds the resource used per query, which allows us to determine the optimal QFI at fixed resource count. Consider $N$ queries with an arbitrary generator $G$ of spectral width $W=g_{\max}-g_{\min}>0$. We measure the count in \cref{eq:Count} from its lowest eigenvalue $g_{\min}$, as energy is measured from the ground state. The optimal QFI of the complete output, including any control and auxiliary systems, has the following closed form.
\begin{theorem}
\label{thm:Levels}
For $N$ queries of $G$ at a fixed count $0 \le C_\theta \le N W$, the QFI of any protocol with parameter-independent inputs, known operations, and either definite or coherently superposed orders satisfies
\begin{equation}
F(C_\theta)\leq4 C_\theta(N W-C_\theta).
\label{eq:Frontier}
\end{equation}
For any count, this maximum is attained by superposing two orders with weights $1-C_\theta/(N W)$ and $C_\theta/(N W)$, in which all queries act on the lowest and highest eigenstates, respectively. A definite-order strategy also attains this maximum.

\end{theorem}
Thus, the spectral width determines both the largest QFI, $N^2 W^2$, and the count $N W/2$ at which it is attained. For the two orders specified in \cref{thm:Levels}, each order accumulates only a global phase, so $F_0=F_1=0$ and hence $F_{\rm cl}=0$. At $C_\theta=N W/2$, their equal superposition therefore reaches $F_{\rm coh}=4 C_\theta^2$, with the total QFI equal to the gain, saturating both $F\le N^2 W^2$ and the bound in \cref{eq:Means}. A pure superposition of the lowest and highest eigenstates with the same weights achieves the optimum in a definite order. Our proof uses the spectrum of the local generator of the full circuit and the variance bound of Ref.~\cite{BhatiaDavis2000} (see Sec.~S4~A of the SM).

For $N$ queries, the maximum QFI is $N^2 W^2$, so scaling faster than $N^2$ requires the spectral width $W$ of the generator of a single query to grow with $N$. We write this width as $W_N$ to make its dependence on $N$ explicit and consider families of $d$-level probes with fixed coupling, normalization, and parameter units. For example, the generator $X_d^\beta$, with
$X_d=\sum_{j=0}^{d-1} j |j\rangle\langle j|$ and fixed $\beta>0$, has width $(d-1)^\beta$. Choosing $d=N+1$ then gives $W_N=N^\beta$. The following bounds quantify the resource count required to attain a fixed fraction of the maximum QFI.
\begin{corollary}
\label{cor:Growth}
If the spectral width grows with the number of queries as $W_N=\chi N^q$, with fixed $\chi,q>0$, every strategy satisfies
\begin{equation}
F\le4 C_\theta(\chi N^{1+q}-C_\theta)
\le\chi^2 N^{2+2 q}.
\label{eq:Growth}
\end{equation}
For fixed $\kappa\ge1$, any strategy that attains at least a fraction $1/\kappa^2$ of the QFI upper bound must satisfy
\begin{equation}
\begin{aligned}
C_\theta&\ge\frac{\chi N^{1+q}}{2}
\left(1-\sqrt{1-\kappa^{-2}}\right)\\
&\ge\frac{\chi N^{1+q}}{4\kappa^2}.
\end{aligned}
\label{eq:Resource}
\end{equation}
\end{corollary}

The proof is given in Sec.~S4~B of the SM. For $\kappa=1$, the required count $\chi N^{1+q}/2$ is precisely where the QFI is maximal. The QFI can therefore reach arbitrarily high powers $N^{2+2 q}$ of the number of queries, with the highest power determined by the growth of the spectral width. Any strategy that achieves this scaling has a resource count of order $N^{1+q}$, so the largest QFI is quadratic in the required count.

Conversely, a desired scaling $F\propto N^r$, with $r>2$, requires the spectral width to grow at least as $N^{(r-2)/2}$. When the width grows at precisely this rate, any strategy that achieves this scaling uses a count of order $N^{r/2}$, evaluated by \cref{eq:Count}. For a generator whose width grows as $d^\beta$, such as $X_d^\beta$, the number of levels must accordingly grow at least as $N^{(r-2)/(2\beta)}$. The $SU(d)$ generators with a fixed Hilbert-Schmidt norm have bounded spectral widths independent of $d$. Their QFI therefore grows at most quadratically with the number of queries, irrespective of $d$ or the causal order \cite{Giovannetti2006,Wei2026}.

\textit{Example in discrete-variable systems.}\textemdash
To saturate the $q=2$ bound, take $G=\chi X_d^2$ on $d=N+1$ levels, with input $|0\rangle$. The known operation $e^{-\iu P_d} |j\rangle=|(j+1)\bmod d\rangle$ is the cyclic shift of the discrete Heisenberg-Weyl group, generated by the discrete momentum $P_d$. The two orders give $e^{-\iu N\theta\chi X_d^2} e^{-\iu N P_d} |0\rangle=e^{-\iu\chi N^3\theta} |N\rangle$ and $e^{-\iu N P_d} e^{-\iu N\theta\chi X_d^2} |0\rangle=|N\rangle$. All queries act on eigenstates with eigenvalue $\chi N^2$ in the first order and zero in the second. Their superposition makes the difference between these global phases visible in the control. With $W_N=\chi N^2$, their equal superposition reaches $F=4 C_\theta^2$ at $C_\theta=N W_N/2=\chi N^3/2$, the $q=2$ case of \cref{cor:Growth}. 
Section~S6~A of the SM extends this analysis to $G=\chi X_d^\beta$ and describes the crossover in QFI scaling as $N$ increases at fixed $d$.
For normalized discrete position and momentum operators, Sec.~S6~B derives the dimension required to recover the leading-order continuous-variable QFI gain and resource count.
It also shows that discrete Gaussian inputs achieve $F_{\rm ctrl}=\Theta(N^4)$ for $d=\Theta(N^2)$ in the quantum switch of displacements.

\emph{Conclusions.}\textemdash
We have introduced a resource count that captures how much each encoding operation uses and how this use accumulates, and that recovers the mean energy and the number of queries in special cases.
Evaluating the count in the states actually entering the queries yields a Heisenberg bound on the worst-case estimation error over an interval, in definite or coherently superposed orders.
In terms of this count, schemes with apparent super-Heisenberg scaling based on nonlinear interactions, critical dynamics, noncommuting operations, and superposed orders all have a QFI quadratic in $C$.

For an equal superposition of two causal orders on a common parameter-independent pure input, the QFI gain over the corresponding classical mixture equals the squared difference in their accumulated generator means and is bounded by $4 C^2$. The quantum switch of displacements with vacuum input asymptotically saturates this bound. The quartic QFI of the control is accompanied by a count scaling as $N^2$.

Finite spectra yield the exact optimal QFI at a fixed count, attainable in both definite and coherently superposed orders. A QFI growing faster than quadratically with the number of queries requires increasing spectral widths. The dimension required for a given QFI scaling depends on the coupling and normalization, while the largest QFI remains quadratic in the count required to attain it.
When the count is unconstrained, the two orders with extremal accumulated means maximize the gain from coherence. Extending these results to noisy dynamics and constructing an estimator over the full parameter interval remain open.

\begin{acknowledgments}
This work was supported by Quantum Science and Technology-National Science and Technology Major Project (Grants No. 2024ZD0302401), National Natural Science Foundation of China (No. 12125402, No. 12534016, No. 12405005, No.~62575232, and No.~92676211), and Beijing Natural Science Foundation (Grant No. Z240007). S.L. acknowledges the China Postdoctoral Science Foundation (No. 2023M740119). Y.X. acknowledges the support by the Key R\&D Project in Shaanxi Province (Grant No.~2026RC-KJXX-003). V.S.~is supported by the National Research Foundation, Singapore through the National Quantum Office, hosted in A*STAR, under its Centre for Quantum Technologies Funding Initiative (S24Q2d0009).

\end{acknowledgments}

$^{\ddagger}$H. Wang and S. Liu contributed equally to this work.

\bibliography{references}

\clearpage
\onecolumngrid
\section*{End Matter}
\twocolumngrid
\setcounter{equation}{0}
\renewcommand{\theequation}{E\arabic{equation}}
\renewcommand{\theHequation}{endmatter.\arabic{equation}}

\emph{Resource count and its properties.}\textemdash
For a single query with self-adjoint generator $G$, input $\rho$, and spectral measure $E_G$, the count in \cref{eq:Count} is given by
\begin{equation}
c=\int_{\mathbb R}|\lambda-g| 
\Tr[\rho E_G(\mathrm d\lambda)].
\label{eq:SpectralCount}
\end{equation}
It requires a finite first absolute moment for discrete or continuous spectra. 
The integrand $|\lambda-g|$ is determined by the following three properties.

\textit{(i) Spectral averaging.} The measure $\operatorname{Tr}[\rho E_G(\mathrm d\lambda)]$ is the probability distribution of the generator in the input state. Let a continuous function $\varphi(k)$ denote the contribution of a spectral component at $k=\lambda-g$ to the count. The count of a query is the expectation value of $\varphi$ with respect to this distribution.

\textit{(ii) Additivity under subdivision.} Consider a query divided into $r$ adjacent equal parts, each with generator $G/r$ and reference value $g/r$. Each part commutes with $G$ and therefore leaves its spectral distribution unchanged. Additivity of the count requires $\varphi(k)=r\varphi(k/r)$ for any integer $r\ge1$. Continuity then gives $\varphi(k)=k\varphi(1)$ for $k\ge0$. By contrast, a known operation that does not commute with $G$ generally alters this distribution and can thereby change the count of subsequent queries.

\textit{(iii) Symmetry under sign reversal.} A reversal of the sign convention for the parameter maps $k$ to $-k$ and leaves the count invariant. This implies $\varphi(-k)=\varphi(k)$. The normalization $\varphi(1)=1$ then yields $\varphi(k)=|k|$.

The identities $|V^\dagger A V|=V^\dagger|A|V$ and $|\bigoplus_b A_b|=\bigoplus_b|A_b|$ show that the count is evaluated in the actual input states of the queries and averaged with the weights $w_b$ of the orders. The reference values are input-independent and common to all orders. Linear changes of the units of the parameter rescale the generators and reference values together, and hence $C$ and $\sqrt F$ identically.

\emph{Examples of the resource count.}\textemdash
Table~\ref{tab:Examples} lists the resource count $C$ and the QFI $F$ of six schemes with enhanced precision.
We use $[X,P]=\iu I$, the vacuum state $|{\rm vac}\rangle$ with $\langle X^2\rangle=\langle P^2\rangle=1/2$, and zero reference values.

\textit{(1) Many-body interactions.}
For a coupling among every $k\ge2$ of $N$ qubits \cite{Boixo2007}, the error scales as $N^{-k}$.
The probe starts in the state $(|0\rangle^{\otimes N}+|1\rangle^{\otimes N})/\sqrt2$.
The encoding operation $e^{-\iu\gamma t h_0}$ is applied once, with the parameter $\gamma$ and the generator $t h_0$.
Here $t$ is the evolution time and $h_0=\sum_{1\leq j_1<\cdots<j_k\leq N}\Pi_{j_1}\cdots\Pi_{j_k}$, where we choose the projector $\Pi_j=|1\rangle\langle1|$ on qubit $j$.
The final state is $(|0\rangle^{\otimes N}+e^{-\iu\gamma t\binom Nk} |1\rangle^{\otimes N})/\sqrt2$.
The count and the QFI are
\begin{equation}
\begin{aligned}
C&=\frac t2\binom Nk,\\
F&=t^2\binom Nk^2 = 4 C^2.
\end{aligned}
\label{eq:ExKBody}
\end{equation}
The local estimation error $1/\sqrt F$ scales as $N^{-k}$ and equals $1/(2 C)$.

\textit{(2) Exponential enhancement.}
For a coupling among all $N$ qubits \cite{PhysRevLett.100.220501}, the error is $2^{-N}$ and decreases exponentially with $N$.
The probe starts in the state $|{\uparrow}\rangle^{\otimes N}$.
The encoding operation $e^{-\iu\theta G}$ is applied once, with the parameter $\theta$ and the generator $G=2^{N-1}(|{\uparrow}\rangle\langle{\downarrow}|^{\otimes N}+|{\downarrow}\rangle\langle{\uparrow}|^{\otimes N})$.
The final state is $\cos(2^{N-1}\theta) |{\uparrow}\rangle^{\otimes N}-\iu\sin(2^{N-1}\theta) |{\downarrow}\rangle^{\otimes N}$.
The count and the QFI are
\begin{equation}
\begin{aligned}
C&=2^{N-1},\\
F&=4^N = 4 C^2.
\end{aligned}
\label{eq:ExNBody}
\end{equation}
The local estimation error $1/\sqrt F$ equals $2^{-N}=1/(2 C)$.

\textit{(3) Photon-photon interaction.}
For a coupling between pairs of $N$ unentangled photons \cite{Napolitano2011}, the error scales as $N^{-3/2}$.
The probe consists of a fixed number $N$ of photons, each with the two polarization states $|{+}\rangle$ and $|{-}\rangle$, and starts in the product state $[(|{+}\rangle+|{-}\rangle)/\sqrt2]^{\otimes N}$.
The encoding operation $e^{-\iu\theta S_0 S_z}$ is applied once, with the parameter $\theta$ and the generator $S_0 S_z$, where $S_z=\sum_{j=1}^N(|{+}\rangle\langle{+}|-|{-}\rangle\langle{-}|)_j/2$ and $S_0=N/2$ is half the photon number.
The final state is $[(e^{-\iu N\theta/4} |{+}\rangle+e^{\iu N\theta/4} |{-}\rangle)/\sqrt2]^{\otimes N}$.
In the initial state, $S_z$ has zero mean and the variance $N/4$.
For $N\gg1$, the count and the QFI are
\begin{equation}
\begin{aligned}
C&\simeq \frac{N^{3/2}}{2\sqrt{2\pi}},\\
F&=\frac{N^3}4 \simeq 2\pi C^2.
\end{aligned}
\label{eq:ExTwoPhoton}
\end{equation}
The local estimation error $1/\sqrt F$ scales as $N^{-3/2}$ and approaches $1/(\sqrt{2\pi} C)$.

\textit{(4) Single-mode shearing.}
In noncommutativity-enhanced metrology \cite{Kong2026}, known operations that do not commute with the generator give error scalings faster than the Heisenberg scaling $N^{-1}$ in a definite order of $N$ queries.
The following scheme is an instance.
The probe starts in the state $|{\rm vac}\rangle$.
First, the known operation $V=e^{-\iu X^2}$ is applied $N$ times, which transforms $P$ into $P-2 N X$ and increases $\langle P^2\rangle$ from $1/2$ to $(1+4 N^2)/2$.
Then the encoding operation $U_\theta=e^{-\iu\theta P^2}$, with the parameter $\theta$ and the generator $P^2$, is applied $N$ times.
The final state is $e^{-\iu N\theta P^2} e^{-\iu N X^2} |{\rm vac}\rangle$.
Each of the $N$ queries contributes $(1+4 N^2)/2$ to the count.
The count and the QFI are
\begin{equation}
\begin{aligned}
C&=\frac{N(1+4 N^2)}2,\\
F&=2 N^2(1+4 N^2)^2 = 8 C^2.
\end{aligned}
\label{eq:ExShear}
\end{equation}
The local estimation error $1/\sqrt F$ equals $1/(2\sqrt2 C)$. 

\textit{(5) Critical evolution.}
In criticality-assisted preparation \cite{KongCritical2026}, a known evolution near a critical point precedes the encoding and gives an enhancement of the QFI that diverges at the critical point, without additional energy or sensing time.
The probe starts in the state $|{\rm vac}\rangle$.
First, the known operation $e^{-\iu t_c H_c}$ is applied, where $H_c=\omega[P^2+(1-g^2) X^2]/2$ is the effective Hamiltonian of the quantum Rabi model with the critical point $g=1$ and $t_c=\pi/(2\omega\sqrt{1-g^2})$.
The known operation increases the variance of $X$ from $1/2$ to $1/[2(1-g^2)]$.
Then the encoding operation $e^{-\iu p t_p X}$, with the parameter $p$ and the generator $t_p X$, is applied once, where $t_p$ is the encoding time.
The final state is $e^{-\iu p t_p X} e^{-\iu t_c H_c} |{\rm vac}\rangle$.
The count and the QFI are
\begin{equation}
\begin{aligned}
C&=\frac{t_p}{\sqrt{\pi(1-g^2)}},\\
F&=\frac{2 t_p^2}{1-g^2} = 2\pi C^2.
\end{aligned}
\label{eq:CriticalVariance}
\end{equation}
The local estimation error $1/\sqrt F$ scales as $\sqrt{1-g^2}$ and equals $1/(\sqrt{2\pi} C)$.

\textit{(6) Superposed orders.}
For $N$ position displacements and $N$ momentum displacements in a superposition of two orders \cite{Zhao2020,Yin2023}, the error scales as $N^{-2}$, which is called super-Heisenberg scaling.
The control qubit starts in the state $(|0\rangle+|1\rangle)/\sqrt2$, and the probe starts in the state $|{\rm vac}\rangle$.
If the control qubit is in $|0\rangle$, first the $N$ position displacements $e^{-\iu x_j P}$ are applied, and then the $N$ momentum displacements $e^{\iu p_k X}$ are applied.
If the control qubit is in $|1\rangle$, first the $N$ momentum displacements are applied, and then the $N$ position displacements are applied.
The final state of the control qubit is $(e^{\iu N^2 A} |0\rangle+|1\rangle)/\sqrt2$, where $A=\bar x\bar p$ is the product of the mean displacements $\bar x$ and $\bar p$, and the final state of the probe is the same for $|0\rangle$ and $|1\rangle$.
The control qubit thus encodes only the product $A$, and both mean displacements may be unknown.
For any parameter variation normalized by $\bar p\partial_\theta\bar x+\bar x\partial_\theta\bar p=1$, the relative phase $N^2 A$ implies $C\ge N^2/2$ by \cref{eq:Means}.
We evaluate the count by varying $\bar p$ for fixed nonzero $\bar x$.
In this direction, the momentum displacements have the generator $-X/\bar x$, which acts on position distributions centered at $N\bar x$ if the control qubit is in $|0\rangle$ and at $0$ if the control qubit is in $|1\rangle$, so that the means of the generator differ by $N$ in magnitude per query.
The count and the QFI of the control qubit are
\begin{equation}
\begin{aligned}
C&=\frac{N^2}2+O(N),\\
F&=N^4 \simeq 4 C^2.
\end{aligned}
\label{eq:ExSwitch}
\end{equation}
The local estimation error $1/\sqrt F$ equals $N^{-2}$ and approaches $1/(2 C)$ (see Sec.~S5 of the SM \cite{SupplementalMaterial}).

Besides the six schemes in Table~\ref{tab:Examples}, in which the operations are applied one after another, the count also applies when a known Hamiltonian acts during the encoding.
For a bosonic mode with the Hamiltonian $\omega\hat n+\beta H_1$, where $\hat n=a^\dagger a$, the frequency $\omega$ is the parameter, and $\beta H_1$ is a known nonlinear term \cite{39bt-37yl}, the sum in \cref{eq:Count} over queries of duration $\mathrm d t$ becomes $C=\int_0^T\langle\hat n\rangle_t\mathrm d t$ for an evolution of duration $T$.
The count is the time integral of the mean photon number, which includes the photons generated by the known nonlinear term.
By \cref{thm:Error}, a frequency error that decreases faster than $1/T$ requires a mean photon number that grows with $T$.

\clearpage
\onecolumngrid
\allowdisplaybreaks
\setcounter{secnumdepth}{2}
\setcounter{section}{0}
\setcounter{equation}{0}
\setcounter{table}{0}
\renewcommand{\thesection}{S\arabic{section}}
\renewcommand{\theequation}{S\arabic{equation}}
\renewcommand{\thetable}{S\arabic{table}}
\renewcommand{\thefigure}{S\arabic{figure}}
\makeatletter
\renewcommand{\theHsection}{supplement.\arabic{section}}
\renewcommand{\theHequation}{supplement.\arabic{equation}}
\makeatother
\begin{center}
{\large\bfseries Supplemental Material\par}
\vspace{.3em}
\end{center}
\setcounter{figure}{0}

\section{Proof of Theorem~1}
\label{sec:Theorem1}

We use the queries $e^{-\iu\theta\Gamma_j}$ with $\Gamma_j\equiv G_j-g_j\one$. Let us denote by $|\Psi_{j}^\theta\rangle$ the purified input of query $j$, whose reduced state is $\rho_j^\theta$; the output of query $j$ is $\ket{\Phi^\theta_{j}}=e^{-i\theta \Gamma_j}\ket{\Psi_{j}^\theta}$. Between queries, the state could be acted upon by a parameter-independent unitary i.e.~$|\Psi_j^\theta\rangle=V_{j-1} |\Phi_{j-1}^\theta\rangle$. 

Consider now two values of the parameter in the interval $I$, $\theta$ and $\theta'=\theta+\delta$, where without loss of generality we can set $\delta>0$. Let $z_j=\langle \Phi^\theta_{j} |\Phi^{\theta'}_{j}\rangle$ denote the overlap between the states associated to those values after query $j$, with $z_0=1$. Noticing that $z_{j-1}=\langle\Psi_j^\theta |\Psi_j^{\theta'}\rangle$ because $V_{j-1}$ is independent of $\theta$, we have
\begin{equation}
z_j-z_{j-1}=\langle\Psi_j^\theta|\bigl(e^{-\mathrm{i}\delta\Gamma_j}-I\bigr) |\Psi_j^{\theta'}\rangle .
\end{equation} The scalar inequality $|e^{-\iu\delta u}-1|\le\delta|u|$ implies the factorization $e^{-\iu\delta\Gamma_j}-I=|\Gamma_j|^{1/2} B_j|\Gamma_j|^{1/2}$ with $\|B_j\|\le\delta$.
For unbounded $\Gamma_j$, the factorization is understood in the quadratic-form sense for states with finite first absolute moments, without requiring finite variances. For $c_j(\theta)=\Tr[\rho_j^\theta|\Gamma_j|]$, the Cauchy-Schwarz inequality bounds the change in overlap at each query by $\delta\sqrt{c_j(\theta) c_j(\theta')}$. If these changes are summed and the same inequality is applied to the sum over the queries, we obtain
\begin{equation}
|1-z_M|\le|\delta|\sum_j\sqrt{c_j(\theta) c_j(\theta')}
\le|\delta|\sqrt{C_\theta C_{\theta'}}.
\label{eq:Overlap}
\end{equation}
It follows that $|z_M|\ge(1-C_I\delta)_+$, where $(u)_+=\max\{u,0\}$. We now relate this overlap to the errors of a common measurement and estimator, whose outcome distributions $p_0$ and $p_1$ at the two parameter values satisfy $\int\sqrt{p_0 p_1}\ge|z_M|$.
With $\delta=(\hat\theta-\theta)-(\hat\theta-\theta')$, the Cauchy-Schwarz inequality gives $\delta\int\sqrt{p_0 p_1}\le\epsilon_0+\epsilon_1\le2\Delta_I$, where $\epsilon_0,\epsilon_1$ are the root-mean-square errors at the two points. Combining these bounds, we obtain
\begin{equation}
\Delta_I\ge\frac12\sup_{0<\delta\le\ell}\delta(1-C_I\delta)_+ = \left\{\begin{array}{ll} 1/(8 C_I)&\textrm{for $\delta=1/(2 C_I)$, if $C_I\ell\ge1/2$}\\\frac{1}{2}\ell(1-C_I\ell)&\textrm{for $\delta=\ell$, otherwise}
\end{array}\right. .
\label{eq:FullIntervalx}
\end{equation}
The statement of the theorem refers to the first case, which is the only one that guarantees a decent estimate. Indeed, the bound on the second line (small value of $C_I$) is such that $\Delta_I> \ell/4$, which is a very bad estimate (the worst estimate being $\Delta_I= \ell/2$).

For a coherent superposition of orders, we apply the bound to each order, average with the corresponding weights, and use the Cauchy-Schwarz inequality once more to obtain the same bound in terms of the averaged count.

\section{proof of Proposition~1}
\label{supp:local_QFI}
Let $|\psi_0\rangle$ be a parameter-independent purification of the input, and let $V_j$ denote the evolution preceding query $j$. In the query input $|\psi_j\rangle=V_j |\psi_0\rangle$, write $\mu_j=\langle G_j\rangle_j$ and $\sigma_j^2=\langle(G_j-\mu_j I)^2\rangle_j$. Differentiating the full evolution $U_\theta$ gives the input-side generator $K_\theta=i U_\theta^\dagger\partial_\theta U_\theta=\sum_j V_j^\dagger G_j V_j$, since the controls are parameter independent. The purified output has QFI $4\operatorname{Var}_{\psi_0}(K_\theta)$, and tracing out auxiliary systems cannot increase it. Subtracting the mean of each term and applying the triangle inequality gives
\begin{equation}
\begin{aligned}
\frac{\sqrt F}{2}
&\le \left\|\sum_j V_j^\dagger(G_j-\mu_j I) |\psi_j\rangle\right\|\\
&\le \sum_j \|(G_j-\mu_j I) |\psi_j\rangle\|
=\sum_j \sigma_j .
\end{aligned}
\label{eq:VarianceBound}
\end{equation}

Let $c_j=\langle |G_j-g_j I |\rangle_j$ be the count for query $j$, so that $C=\sum_j c_j$. Since $\langle (G_j-g_j I)^2\rangle_j=\sigma_j^2+(\mu_j-g_j)^2$, the assumed second-moment bound gives
\begin{equation}
4\sigma_j^2 \le 4\langle (G_j-g_j I)^2\rangle_j \le B c_j^2.
\label{eq:MomentCondition}
\end{equation}
Thus $2\sigma_j\le\sqrt{B} c_j$ for every query. Summing over $j$ and using Eq.~\eqref{eq:VarianceBound}, we obtain $\sqrt{F}\le 2\sum_j\sigma_j\le\sqrt{B} C$, and hence $F\le B C^2$. This bound also holds for coherently superposed causal orders.

If the generator distribution is Gaussian at each query, its mean is also a median and thus minimizes the mean absolute deviation. It follows that $c_j\ge\langle|G_j-\mu_j I |\rangle_j=\sqrt{2/\pi} \sigma_j$, giving $F\le 2\pi C^2$. Without control of the generator fluctuations, a fixed mean count alone need not bound the local QFI~\cite{Berry2012,Tsang2012}.

\section{QFI gain from coherently superposed orders}
\subsection{Proof of Proposition~2}
\label{sec:ProofMeans}
For the QFI gain, differentiation of an ordered product gives $h_b=\sum_j W_{j,b}^\dagger G_{j} W_{j,b}$, where $W_{j,b}$ is the evolution preceding query $j$ in order $b$. Thus, $\mu_b$ sums the means of the generators in the actual input states. For a common parameter-independent pure input, orthogonal control states and parameter-independent weights, differentiation of
$|\Phi_\theta\rangle
=\sum_b\sqrt{w_b} |b\rangle U_b(\theta) |\psi\rangle$
gives
$\langle\partial_\theta\Phi |\partial_\theta\Phi\rangle
=\sum_b w_b\langle h_b^2\rangle$
and
$\langle\Phi |\partial_\theta\Phi\rangle
=-\iu\sum_b w_b\mu_b$.
The QFI formula for pure states \cite{RevModPhys.90.035006,Liu_2020} therefore yields
\begin{equation}
F_{\rm coh}
=\sum_b w_b F_b+4\Var_{\bm w}(\mu_b).
\label{eq:MultiDecomposition}
\end{equation}
The classical mixture retaining the label is block diagonal, as is its symmetric logarithmic derivative, and hence has $F_{\rm cl}=\sum_b w_b F_b$. For any fixed set of means, $\Var_{\bm w}(\mu_b)\le(\mu_+-\mu_-)^2/4$, with equality for equal weights at the two extremes. This proves \cref{eq:ResponseRange} and the maximum over weights when the count is unconstrained.

To bound the gain by the count, let $C_b$ be the count in order $b$ and $C_\theta=\sum_b w_b C_b$. Set $\gamma=\sum_j g_j$, using the same reference $g_j$ for each encoding operation in all orders. Define $x_b=\mu_b-\gamma$. The query expansion, the triangle inequality, and $|\langle A\rangle|\le\langle|A |\rangle$ for self-adjoint $A$ give $|x_b|\le C_b$.

Let $L\ge2$ be the number of orders with positive weight and set $w_{\min}=\min_b w_b>0$. Since $\sum_b w_b=1$, we have $w_{\min}\le1/L\le1/2$, so $K=(1-w_{\min})/w_{\min}\ge1$. Subtracting the common reference leaves the variance unchanged, $\Var_{\bm w}(\mu_b)=\Var_{\bm w}(x_b)$. Expanding the squared mean and separating its diagonal and off-diagonal terms yields
\begin{equation}
\begin{aligned}
\Var_{\bm w}(x_b)&=\sum_b w_b x_b^2-\Bigl(\sum_b w_b x_b\Bigr)^2\\
&=\sum_b(w_b-w_b^2) x_b^2-2\sum_{b<b'} w_b w_{b'} x_b x_{b'}.
\end{aligned}
\end{equation}
Since $w_b\ge w_{\min}$, the diagonal coefficients obey $w_b(1-w_b)=w_b^2(w_b^{-1}-1)\le K w_b^2$. Bounding each cross term by $-x_b x_{b'}\le|x_b x_{b'}|$, and then using $K\ge1$, gives
\begin{equation}
\begin{aligned}
\Var_{\bm w}(x_b)&\le K\Bigl[\sum_b w_b^2|x_b|^2+2\sum_{b<b'} w_b w_{b'}|x_b x_{b'}|\Bigr]\\
&=K\Bigl(\sum_b w_b|x_b|\Bigr)^2\leq K C_\theta^2.
\end{aligned}
\end{equation}
Together with $F_{\rm coh}-F_{\rm cl}=4\Var_{\bm w}(\mu_b)$, this gives $F_{\rm coh}-F_{\rm cl}\le4[(1-w_{\min})/w_{\min}] C_\theta^2$, proving \cref{eq:WeightedMeans}. For two equally weighted orders, $w_{\min}=1/2$ and $K=1$, which recovers $F_{\rm coh}-F_{\rm cl}\le4 C_\theta^2$ in \cref{eq:Means}.

\subsection{Expansion of the accumulated generator means}
\label{sec:QueryExpansion}
Consider $n$ queries generated by the same operator $G$. For order $b$, let $n_{a,b}$ denote the number of queries that follow the known operation
$V_a$. The change in $\langle G\rangle$ across $V_a$ is
$\Delta g_{a,b}=\langle G\rangle_{a+,b}-\langle G\rangle_{a-,b}$,
where $a+$ and $a-$ denote the states immediately after and before $V_a$, respectively. Each query $e^{-i\theta G}$ preserves $\langle G\rangle$. Thus, in the sum over queries, the initial mean enters $n$ times and each change $\Delta g_{a,b}$ enters $n_{a,b}$ times:
\begin{equation}
\mu_b=n\langle G\rangle_{\rm in}+\sum_a n_{a,b}\Delta g_{a,b}.
\end{equation}
For order probabilities $w_b$, the variance of these branch means is
\begin{equation}
\Var_{\bm w}(\mu_b)
=\sum_b w_b(\mu_b-\bar\mu)^2
=\sum_{b<b'} w_b w_{b'}(\mu_b-\mu_{b'})^2,
\qquad
\bar\mu=\sum_b w_b\mu_b .
\end{equation}
The QFI gain from coherence between orders equals four times this variance. The common input term cancels in each pairwise difference, giving
\begin{equation}
\begin{aligned}
F_{\rm coh}-F_{\rm cl}
&=4 \Var_{\bm w}(\mu_b)\\
&=4\sum_{b<b'} w_b w_{b'}
\left[\sum_a\bigl(n_{a,b}\Delta g_{a,b}
-n_{a,b'}\Delta g_{a,b'}\bigr)\right]^2 .
\end{aligned}
\label{eq:Reuse}
\end{equation}
For two orders, the gain is $4 w_0 w_1(\mu_0-\mu_1)^2$. For equal weights $w_0=w_1=1/2$, it reduces to $(\mu_0-\mu_1)^2$.

\section{Optimal QFI and resource requirements for finite spectra}
\subsection{Proof of Theorem~2}
\label{sec:ProofSpectrum}
We prove \cref{thm:Levels} by applying the variance bound of Ref.~\cite{BhatiaDavis2000} to the local generator of the full circuit. Let $V_{j,\theta}$ be the joint evolution preceding query $j$, including any control and auxiliary systems. Subtracting $g_{\min}$ from $G$ in each query removes the same total phase in all orders and gives the local generator
\begin{equation}
\begin{aligned}
\bar h_\theta&=h_\theta-n g_{\min} I\\
&=\sum_{j=1}^n V_{j,\theta}^\dagger
[(G-g_{\min} I)\otimes I] V_{j,\theta},\\
0&\le\bar h_\theta\le n W I.
\end{aligned}
\label{eq:PositiveGenerator}
\end{equation}
For coherently superposed orders, the generator is block diagonal in the control states and satisfies the same operator bounds. The expansion over the queries and \cref{eq:Count} give $\operatorname{Tr}(\rho_0\bar h_\theta)=C_\theta$. Since $\bar h_\theta^2\le n W\bar h_\theta$, the QFI satisfies
\begin{equation}
\begin{aligned}
F&\le4\left[\operatorname{Tr}(\rho_0\bar h_\theta^2)-C_\theta^2\right]\\
&\le4 C_\theta(n W-C_\theta).
\end{aligned}
\label{eq:CountVariance}
\end{equation}
For a mixed input, purifying $\rho_0$ preserves the count and provides the first inequality. The argument holds for any parameter value, even when $C_\theta$ varies with $\theta$. For queries with distinct generators and reference values at their lowest eigenvalues, $\sum_j W_j$ replaces $n W$. Maximizing over the count gives $F\le(\sum_j W_j)^2$. The mean of each generator lies within its spectrum, so the same sum also bounds $\mu_+-\mu_-$. If each width grows as $d^\beta$, this bound gives $F=O(N^2 d^{2\beta})$, which yields the requirement on the dimension stated in the main text.

To saturate the bound, we choose the lowest and highest eigenstates $|g_{\min}\rangle$ and $|g_{\max}\rangle$, and a known unitary $V$ with $V |g_{\min}\rangle=|g_{\max}\rangle$.
On the common input $|g_{\min}\rangle$, the orders $V U_\theta^n$ and $U_\theta^n V$ have the same target state and a relative phase $n W\theta$.
We give the latter order weight $p=C_\theta/(n W)$.
Its count is $n W$, the other order has count zero, and their superposition has
\begin{equation}
C_\theta=p n W,\qquad F=4 p(1-p)(n W)^2.
\label{eq:EndpointAttainment}
\end{equation}
This proves that \cref{eq:Frontier} is attained for any allowed count.
In a definite order, the input $\sqrt{1-p} |g_{\min}\rangle+\sqrt p |g_{\max}\rangle$, followed by $n$ queries, gives the same count and QFI.

\subsection{Proof of Corollary~1}
\label{sec:ProofGrowth}
Let $B_N\equiv N W_N=\chi N^{1+q}$. Setting $n=N$ and $W=W_N$ in \cref{eq:CountVariance} gives
\begin{equation}
F\le 4 C_\theta(B_N-C_\theta)
= B_N^2-(B_N-2 C_\theta)^2
\le B_N^2,
\end{equation}
which proves \cref{eq:Growth}. A strategy that attains at least a fraction $\kappa^{-2}$ of this upper bound satisfies $F\ge B_N^2/\kappa^2$. Combining the two inequalities gives $|B_N-2 C_\theta|\le B_N\sqrt{1-\kappa^{-2}}$, and hence
\begin{equation}
C_\theta\ge \frac{B_N}{2}\bigl(1-\sqrt{1-\kappa^{-2}}\bigr)
\ge \frac{B_N}{4\kappa^2}.
\end{equation}
The last step uses $1-\sqrt{1-u}=u/(1+\sqrt{1-u})\ge u/2$ for $0\le u\le1$. The first bound in \cref{eq:Resource} is tight: choosing $p=(1-\sqrt{1-\kappa^{-2}})/2$ in \cref{eq:EndpointAttainment} gives $C_\theta=p B_N$ and $F=4 p(1-p) B_N^2=B_N^2/\kappa^2$. For fixed $\kappa\ge1$, the lower bound and $C_\theta\le B_N$ therefore imply $C_\theta=\Theta(N^{1+q})$ for every strategy meeting the QFI threshold.

\section{Quantum switch of displacements and estimation of a product}
\label{sec:CVSwitch}
In this section, we evaluate the resource count for the continuous-variable protocols used in the main text. We use $[X,P]=\iu I$, vacuum variances $\langle X^2\rangle=\langle P^2\rangle=1/2$, and zero reference values for the encodings generated by quadratures and by their squares.

\emph{Estimation for a fixed position amplitude.}\textemdash
For $N$ position displacements $e^{-\iu x_j P}$ and $N$ momentum displacements $e^{\iu p_k X}$, define $\bar{x}=N^{-1}\sum_j x_j$, $\bar{p}=N^{-1}\sum_k p_k$, and $A=\bar{x}\bar{p}$. The Weyl relation $e^{\iu b X} e^{-\iu a P}=e^{\iu a b} e^{-\iu a P} e^{\iu b X}$ makes the two orders of the two groups differ by the phase $N^2 A$ \cite{Zhao2020}. Their equal superposition has a common target state and a pure control state that depends only on $A$, with $F_{{\rm ctrl},A}=N^4$. Thus, both mean displacements may be unknown while the control is used to estimate their product.

For a vacuum input, the first absolute moment of a displaced quadrature is given by
\begin{equation}
f(u)=\langle0| |X+u| |0\rangle
=\frac{e^{-u^2}}{\sqrt\pi}+u\erf(u).
\label{eq:GaussianAbs}
\end{equation}
It satisfies $|u|\le f(u)\le |u|+f(0)$ and $f(0)=1/\sqrt\pi$.
For fixed $\bar{x}\ne0$, we vary all momentum amplitudes at the rate $1/\bar{x}$ with respect to $A$, which gives the generator $-X/\bar{x}$ for each query. The position distributions entering these queries are centered at $0$ or $N\bar{x}$ in the two orders. Hence, $C_{A|\bar{x}}=N[f(N\bar{x})+f(0)]/(2|\bar{x}|)$ and
\begin{equation}
\frac{N^2}{2}\le C_{A|\bar{x}}\le\frac{N^2}{2}+\frac{N}{\sqrt\pi|\bar{x}|}.
\label{eq:Switch}
\end{equation}
The QFI of the control therefore satisfies $F_{{\rm ctrl},A}\le4 C_{A|\bar{x}}^2$, and the ratio of the two sides tends to one as $N|\bar{x}|\to\infty$. The two definite orders have QFI $2 N^2/\bar{x}^2$ for this input, even though the order with the position displacements first uses a count of order $N^2$. In this order, the increased mean of the generator contributes to the count, while the variance is unchanged.

\emph{Estimation along general parameter directions.}\textemdash
To evaluate the count when both groups are allowed to vary, we fix the vector of amplitudes and differentiate along a curve through it. We write dots for the derivatives with respect to the parameter of the curve, normalized by $\dot A=\bar{p}\dot{\bar{x}}+\bar{x}\dot{\bar{p}}=1$. The generators of the queries are $\dot x_j P$ and $-\dot p_k X$, which gives
\begin{equation}
C_\theta=\frac{f(0)+f(N\bar{p})}2\sum_j|\dot x_j|
+\frac{f(0)+f(N\bar{x})}2\sum_k|\dot p_k|.
\label{eq:TangentCount}
\end{equation}
Since the sums are at least $N|\dot{\bar{x}}|$ and $N|\dot{\bar{p}}|$, \cref{eq:TangentCount} gives $C_\theta\ge N^2(|\bar{p}\dot{\bar{x}}|+|\bar{x}\dot{\bar{p}}|)/2\ge N^2/2$ in every such direction. This is also a direct consequence of \cref{prop:Means}, because the derivative of the relative phase is $N^2$. Holding $\bar{x}$ fixed selects one direction for evaluating the count. An estimator that is valid when both means are unknown must also satisfy \cref{thm:Error} on any interval with fixed $\bar{x}$, where the generators of the queries are fixed.

At a fixed physical point with $u=\max\{|\bar{x}|,|\bar{p}|\}>0$, the minimum over these normalized directions is $c_N(u)=N[f(N u)+f(0)]/(2 u)$. The triangle inequality reduces the minimization to varying one group uniformly, and $c_N'(u)=-N[1+e^{-N^2 u^2}]/(2\sqrt\pi u^2)<0$ selects the larger mean displacement. At $\bar{x}=\bar{p}=0$ the differential of $A$ vanishes, so there is no direction with $\dot A=1$. For the joint output, the quantum Fisher information matrix (QFIM) $H$ in the coordinates $(A,\bar{x})$ gives $H_{AA}=N^4+2 N^2/\bar{x}^2$ and $1/(H^{-1})_{AA}=N^4+2 N^2/(\bar{x}^2+\bar{p}^2)$ when $\bar{x}$ is a nuisance parameter. The contribution $N^4$ of the control depends only on $A$.

\emph{Energy bounds and attainable coefficients.}\textemdash
The count can also be bounded by the oscillator energy at the inputs of the queries.
If $E_*$ is their largest mean oscillator energy, $\langle|X |\rangle\le\sqrt{2 E_*}$ gives $C_{A|\bar{x}}\le N\sqrt{2 E_*}/|\bar{x}|$, hence $F_{{\rm ctrl},A}\le8 N^2 E_*/\bar{x}^2$.
At the start of the group of momentum displacements, the displaced vacuum has the mean energy $N^2\bar{x}^2/2+1/2$.
This bound uses the energy during the encoding, consistently with the count evaluated in the actual input states of the queries.

\section{Finite-dimensional implementations}
\label{sec:FiniteExamples}

The following finite-dimensional constructions saturate the bounds on the QFI in \cref{thm:Levels} and \cref{cor:Growth}.
Realizations with normalized discrete position and momentum operators further quantify the dimension needed to recover the continuous-variable scaling.

\subsection{Cyclic shifts}
\label{sec:FiniteLevels}
Let $G=\sum_{j=0}^{d-1} g(j) |j\rangle\langle j|$ have nondecreasing eigenvalues with $g(0)=0$, and let $S=e^{-\iu P_d}$ satisfy $S |j\rangle=|(j+1)\bmod d\rangle$.
For the input $|0\rangle$, every order of $n$ queries and $m$ shifts ends in $|m\bmod d\rangle$.
The coefficient $\omega_\pi$ of its phase and its count are both equal to the sum of the eigenvalues of the eigenstates on which the queries act.
Only levels up to $k=\min\{m,d-1\}$ are visited, so $0\le\omega_\pi\le n g(k)$.
The orders $S^m U_\theta^n$ and $S^{m-k} U_\theta^n S^k$ realize the two endpoints.
Applying the variance bound in \cref{eq:CountVariance} to this interval, we obtain
\begin{equation}
F_{\rm ctrl}^{\rm opt}(C)=4 C[n g(k)-C].
\label{eq:LevelFrontier}
\end{equation}
For $n g(k)>0$, weights $1-C/[n g(k)]$ and $C/[n g(k)]$ on these two orders saturate the bound.
If $n g(k)=0$, both the count and QFI vanish.

\begin{figure}[t]
\centering
\includegraphics[width=0.5\linewidth]{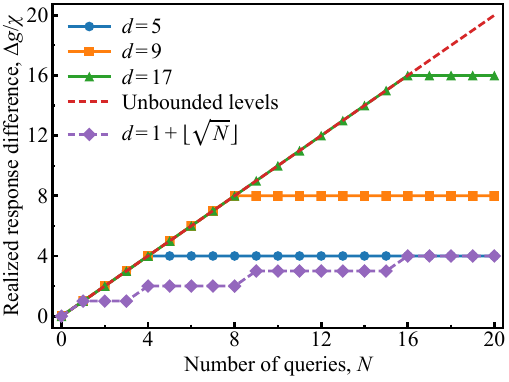}
\caption{Largest difference per query between the means of the generator for the linear spectrum $g(j)=\chi j$ ($\beta=1$), with $n=m=N$ and fixed $\chi>0$. The plotted quantity is $\Delta g/\chi=\min\{N,d-1\}$; markers denote integer numbers of queries, and connecting lines guide the eye. Since $F_{\rm ctrl}^{\rm opt}=N^2(\Delta g)^2$, fixed $d$, $d(N)=1+\lfloor\sqrt N\rfloor$, and $d-1\ge N$ give an asymptotic scaling of the QFI as $N^2$, $N^3$, and $N^4$, respectively.}
\label{fig:ResponseGrowth}
\end{figure}

For $n=m=N$ and $g(j)=\chi j^\beta$, with fixed $\chi>0$ and $\beta>0$, the equal superposition of these two orders gives
\begin{equation}
F_{\rm ctrl}^{\rm opt}(N,d)=\chi^2 N^2\min\{N,d-1\}^{2\beta}.
\label{eq:ShiftGrowth}
\end{equation}
The required count is $\chi N\min\{N,d-1\}^{\beta}/2$.
For $d-1\propto N^\alpha$, with $\alpha\ge0$, the QFI scales as $N^{2+2\beta\min\{\alpha,1\}}$.
For $\beta\ge1$, a QFI scaling as $N^4$ is achieved with $d-1$ of order $N^{1/\beta}$.
Thus, a quadratic spectrum needs a number of levels of order $\sqrt N$ for the same $N^4$ scaling that requires a number of levels of order $N$ with a linear spectrum.
For $0<\beta<1$, the $N$ shifts from $|0\rangle$ limit the exponent to $2+2\beta$, even when more levels are available. The restriction is then set by the levels that these gates can reach.
Figure~\ref{fig:ResponseGrowth} illustrates the linear case $\beta=1$, for which the largest difference per query between the means of the generator is $\Delta g=\chi\min\{N,d-1\}$.
For fixed $d$, this difference saturates and the optimal QFI eventually scales as $N^2$.
For $d-1\ge N$, $\Delta g=\chi N$ gives $F_{\rm ctrl}^{\rm opt}=\chi^2 N^4$, whereas $d(N)=1+\lfloor\sqrt N\rfloor$ gives $F_{\rm ctrl}^{\rm opt}=\Theta(N^3)$.

\subsection{Normalized position encodings and control readout}
\label{sec:FiniteDisplacements}

\emph{Quadratic encodings and requirements on the dimension.}\textemdash
For odd $d=2 J+1$, define $\delta_d=\sqrt{2\pi/d}$ and $\widetilde X_d |j\rangle=j\delta_d |j\rangle$, with $j=-J,\ldots,J$. Its Fourier conjugate $\widetilde P_d$ is chosen so that $e^{-\iu r\delta_d\widetilde P_d}$ shifts the position index upwards by the integer $r$, modulo $d$. The spectral widths are $W(d)=(d-1)\delta_d$ for either quadrature and $W_2(d)=\pi(d-1)^2/(2 d)$ for $\widetilde X_d^2$. Unlike the unit spacing of $X_d$ in the main text, this spacing depends on $d$. Thus, $N$ quadratic queries satisfy $F\le N^2 W_2(d)^2=O(N^2 d^2)$, so a QFI scaling as $N^6$ requires $d=\Omega(N^2)$.

The continuous-variable benchmark uses a vacuum input, $U_\theta=e^{-\iu\theta X^2}$, and $D(a)=e^{-\iu a P}$ for fixed $a>0$. The orders $D(a)^N U_\theta^N$ and $U_\theta^N D(a)^N$ have local generators $N X^2$ and $N(X+N a)^2$. Their means are $N/2$ and $N/2+a^2 N^3$, so an equal superposition with the reference value zero gives
\begin{equation}
C_\theta=\frac N2+\frac{a^2 N^3}{2},\qquad
F_{\rm coh}-F_{\rm cl}=a^4 N^6.
\label{eq:CVQuadraticGain}
\end{equation}
This is the gain of the joint control-target state for possibly different target states.

This scaling of the dimension is reached for $d=2 N^2+1$.
We set $D_N=e^{-\iu a_N\widetilde P_d}$ with $a_N=N\delta_d\to\sqrt\pi$ and $U_\theta=e^{-\iu\theta\widetilde X_d^2}$. Starting from $|0\rangle$, the $N$ displacements reach $|J\rangle$ without wrapping around modulo $d$. The orders $D_N^N U_\theta^N$ and $U_\theta^N D_N^N$ therefore produce this same target state with phases $0$ and $-N W_2(d)\theta$. Their equal superposition has
\begin{equation}
F_{\rm ctrl}=\frac{4\pi^2 N^{10}}{(2 N^2+1)^2},\qquad
C_\theta=\frac{\pi N^5}{2 N^2+1}.
\label{eq:NormalizedSixth}
\end{equation}
With the reference value zero, the counts of the two orders are $0$ and $N W_2(d)$, which gives $F_{\rm ctrl}=4 C_\theta^2$ exactly. The leading gain and count agree with \cref{eq:CVQuadraticGain} at $a=\sqrt\pi$.
The additional count $N/2$ in the continuous-variable example comes from vacuum fluctuations.

\emph{Linear displacements and joint QFI gain.}\textemdash
Define $D_x(t)=e^{-\iu t\widetilde P_d}$ and $D_p(t)=e^{\iu t\widetilde X_d}$, whose amplitudes are continuous although the spectra of their generators are discrete.
For $A=\bar{x}\bar{p}$ with fixed $\bar{x}\ne0$, the orders $U_0=D_p(N\bar{p}) D_x(N\bar{x})$ and $U_1=D_x(N\bar{x}) D_p(N\bar{p})$ have local generators $h_0=-(N/\bar{x}) D_x(N\bar{x})^\dagger\widetilde X_d D_x(N\bar{x})$ and $h_1=-(N/\bar{x})\widetilde X_d$.
For a common parameter-independent pure input $|\psi_d\rangle$, \cref*{eq:Means} gives
\begin{equation}
\frac{F_{{\rm coh},A}-F_{{\rm cl},A}}{N^4}
=\left[\frac{\Delta\widetilde X_d(N\bar{x})}{N\bar{x}}\right]^2,
\label{eq:DiscreteResponse}
\end{equation}
where $\Delta\widetilde X_d(t)=\langle D_x(t)^\dagger\widetilde X_d D_x(t)-\widetilde X_d\rangle_{\psi_d}$.
Canonical quadratures give $\Delta X(t)=t$ and hence the gain $N^4$.
For the finite-dimensional operators, the total QFI satisfies $F_A\le N^2 W(d)^2/\bar x^2=O(N^2 d)$. A scaling as $N^4$ therefore again requires $d=\Omega(N^2)$.

\emph{Control readout.}\textemdash
For equal weights, we write the pure target states as $|\psi_b(A)\rangle$, their overlap as $q=\langle\psi_0 |\psi_1\rangle$, and $\epsilon=1-|q|^2$.
The expectation values $\mu_b$ of their local generators and the QFIs $F_b$ of the two orders imply
\begin{equation}
\sqrt{F_{{\rm ctrl},A}}\ge
\left[|\mu_1-\mu_0|\sqrt{1-\epsilon}
-\frac{\sqrt{F_0}+\sqrt{F_1}}2\sqrt\epsilon\right]_+,
\label{eq:ApproximateReadout}
\end{equation}
where $[u]_+=\max\{u,0\}$.
To prove this, we decompose $|\partial_A\psi_b\rangle=-\iu\mu_b |\psi_b\rangle+|v_b\rangle$, where $v_b\perp\psi_b$ and $\|v_b\|=\sqrt{F_b}/2$.
The component of each output orthogonal to the other has the norm $\sqrt\epsilon$, which gives $|\partial_A q+\iu(\mu_1-\mu_0) q|\le(\sqrt{F_0}+\sqrt{F_1})\sqrt\epsilon/2$.
A local projective measurement along the derivative of the Bloch vector of the control has a Fisher information of at least $|\partial_A q|^2$. The reverse triangle inequality then proves \cref{eq:ApproximateReadout}.
If the target states agree up to a phase for all values of the parameter, the full gain is accessible from the control.

\emph{Attaining the continuous-variable scaling.}\textemdash
Choose the normalized discrete Gaussian packet $|\psi_d\rangle=|\phi_d(0)\rangle$ of Ref.~\cite{Hu2026}, with width parameter $\sigma=\sqrt d$, where $|\phi_d(t)\rangle$ denotes the packet centered at physical position $t$ and zero momentum.
Let $e_d(t)=|\langle\widetilde X_d\rangle_{\phi_d(t)}-t|$ and let $\eta_d(t)$ be the norm of the difference between $D_x(t) |\psi_d\rangle$ and $|\phi_d(t)\rangle$, minimized over an overall phase.
Then $|\Delta\widetilde X_d(t)-t|\le e_d(t)+e_d(0)+2\|\widetilde X_d\|\eta_d(t)$.
By Lemma~S2 and Theorems~S3 and S4 of Ref.~\cite{Hu2026}, these errors and $\sqrt\epsilon$ are exponentially small, up to polynomial factors in $d$, when the displaced packets in both orders stay away from the extreme eigenvalues of $\widetilde X_d$ and $\widetilde P_d$.
For fixed amplitudes, we choose an odd $d=\Theta(N^2)$ large enough that $\max\{|N\bar x|,|N\bar p|\}\le J\delta_d/2$.
This condition gives $\Delta\widetilde X_d(N\bar x)/(N\bar x)=1+o(1)$.
Since $\sqrt{F_b}\le N W(d)/|\bar x|$, the correction in \cref{eq:ApproximateReadout} is $o(N^2)$, which yields $F_{{\rm ctrl},A}\ge N^4[1-o(1)]$.
Together with the upper bound from the spectrum, this establishes that the QFI of the control can reach $\Theta(N^4)$ for a dimension $\Theta(N^2)$.

\end{document}